\pdfoutput=1
\documentclass[a4paper,11pt]{article}
\usepackage[T1]{fontenc}
\usepackage{newtxtext}
\usepackage[varg]{newtxmath}
\usepackage[margin=25mm]{geometry}
\usepackage{graphicx}
\usepackage{amsmath}
\usepackage{booktabs}
\usepackage{array}
\usepackage{framed}%
\usepackage{xurl}
\usepackage{microtype}
\usepackage[hidelinks]{hyperref}
\newcommand{\CatCal}{\emph{calendar time}}
\newcommand{\CatDiff}{\emph{time difference}}
\newcommand{\CatOther}{\emph{non-calendar}}
\newcommand{\RowCal}{Calendar time}
\newcommand{\RowDiff}{Time difference}
\newcommand{\RowOther}{Non-calendar}

\newcommand{\CATDIFF}{\emph{Time difference}}

\title{Prototype Development and Initial Evaluation of an AST-Based Tool
for Detecting the Year 2038 Problem%
\thanks{This paper is an English translation, with some additions, of
the authors' paper in Japanese published in IEICE Technical Report,
vol.~126, no.~282, SS2026-37, pp.~1--6, December~2026.}}

\author{%
  Makoto Matsushita\\
  Osaka University of Medical Sciences\\
  \texttt{m.m3578@osaka-iryou.ac.jp}
  \and
  Hideyuki Oe\\
  Hagoromo University of International Studies\\
  \texttt{hooe@hagoromo.ac.jp}
  \and
  Katsuro Inoue\\
  Ritsumeikan University\\
  \texttt{inoue-k@fc.ritsumei.ac.jp}
}
\date{}

\begin{document}
\maketitle

\begin{abstract}
The Year 2038 problem is the overflow of the signed 32-bit
\texttt{time\_t} type on January 19, 2038. Even after \texttt{time\_t}
is widened to 64 bits, defects caused by assignments to narrower types
or by calendar-boundary checks remain. Building on prior work that
models such defects as the Epoch Overflow Defect (EOD), we developed
y2038detect, a static analysis tool that uses libclang-based AST
analysis to detect the part of EOD that can be decided mechanically by
tracking the \texttt{time\_t} type, and manually reviewed all 400
detections from 49 highly starred C projects on GitHub. We confirmed
74 true defects that can be addressed in the code, but also found that a \texttt{time\_t}
value does not always represent a calendar time: values unrelated to
the calendar, such as random seeds and configuration values, were the
main cause of false positives. Precision in the default mode is about
35\% overall, but reaches about 62\% when the value is a calendar time
itself, whereas values unrelated to the calendar yielded only 1 true
defect out of 131. Type tracking alone is not sufficient to detect the
Year 2038 problem; we consider that temporal classification, that is,
determining whether a value is a calendar time, a time difference, or
unrelated to the calendar, is the key to improving precision.
\end{abstract}

\noindent\textbf{Keywords:} Year 2038 problem, static analysis,
libclang, \texttt{time\_t}, C language

\section{Introduction}
\label{sec:intro}

The Year 2038 problem arises because Unix time~\cite{posix}, which
counts seconds from 00:00:00 UTC on January 1, 1970, exceeds
2,147,483,647, the maximum value of a signed 32-bit integer, at
03:14:07 UTC on January 19, 2038. In C, the \texttt{time\_t}
type~\cite{cstd} that holds Unix time has traditionally been defined as
a signed 32-bit integer in many environments, so an integer overflow
occurs at that moment.

Many implementations are now moving \texttt{time\_t} to 64 bits, but
changing the type definition alone is not a sufficient countermeasure.
The \texttt{int} type remains 32 bits even under the LP64 data
model~\cite{lp64} adopted by most 64-bit Unix-like environments, and
the \texttt{long} type is also 32 bits under the LLP64 data model
adopted by Windows. If code still assigns or casts a \texttt{time\_t}
value to such a type, for example because of the misconception that
``\texttt{int} is also 64 bits in a 64-bit environment,'' the value is
truncated there. Likewise, calendar-boundary checks that presuppose a
32-bit \texttt{time\_t}, such as comparing \texttt{tm\_year} with a
year before 2038 and treating it as the upper limit, cause unintended
behavior after the move to 64 bits. On the other hand, such code
patterns are harmless when the range of the source value is limited by
arithmetic, or when the value has no meaning as a calendar time, such
as a random seed. Simple text search and compiler warnings based on
type information are therefore prone to both false negatives and
false positives.

Finding such defects requires analysis that goes into the syntax and
semantics of the source code, but scrutinizing the code of each project
by hand is a heavy burden. A static analysis tool that detects clearly
defined patterns mechanically is therefore needed. Existing detection
methods~\cite{ohe2023,hoshina2024} require compiling the target or
installing a plugin built for a specific version of LLVM. To examine
many open-source projects, however, a tool that is easy to install and
does not require reproducing each target's build environment is
desirable.

In this paper, we develop a prototype of \textbf{y2038detect}~\cite{y2038detect},
a static analysis tool that detects code locations that cause the
Year 2038 problem in C source code, based on AST analysis with libclang.
y2038detect reports defect candidates by tracking types derived from
\texttt{time\_t}; however, even when a type is derived from
\texttt{time\_t}, its value does not necessarily represent a calendar
time. We therefore manually review all detections from real
open-source projects, assign each detected value to one of three
\emph{temporal classes}, namely a calendar time itself, a time
difference, or a value unrelated to the calendar such as a random seed
or a configuration value, and analyze the correctness of the detections
for each class.
We call this assignment the \emph{temporal classification} of a value.
This clarifies the extent to which type
tracking alone can capture the Year 2038 problem, and where temporal
classification becomes necessary.

The contributions of this paper are threefold:
\begin{itemize}
\item We developed a prototype of y2038detect, a Year 2038 problem
 detection tool based on AST analysis with libclang, which has multiple
 detection patterns and a mechanism for suppressing false positives.
\item We applied y2038detect to 49 highly starred C projects on GitHub,
 and manually reviewed all 400 detections, classifying each as
 true-positive, false-positive, or wontfix.
\item We classified the detected \texttt{time\_t} values into temporal
 classes, and showed that the main cause of false positives is that
 type tracking cannot distinguish whether a value is a calendar time,
 and that restricting detections to values that are calendar times
 raises the precision in the default mode from about 35\% to about 62\%.
\end{itemize}

\section{Design and Implementation of y2038detect}
\label{sec:design}

\subsection{EOD Model}
\label{sec:eod}

\begin{figure}[tb]
\centering
\includegraphics[width=0.9\linewidth]{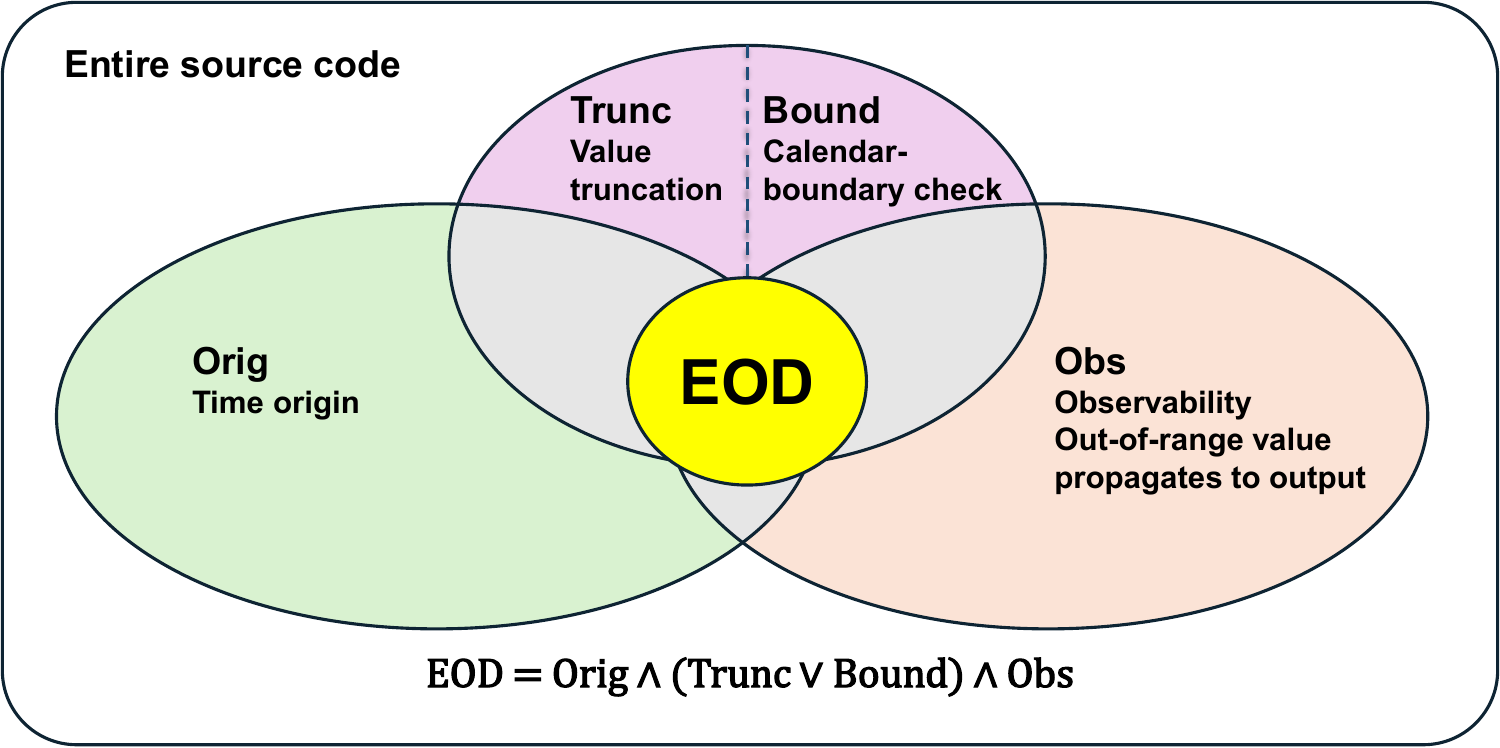}
\caption{Structure of the Epoch Overflow Defect (EOD)~\cite{oe2026llm}}
\label{fig:eod}
\end{figure}

In a separate paper~\cite{oe2026llm}, we modeled the defects that cause
the Year 2038 problem, which we call Epoch Overflow Defects (EOD), as a
logical formula consisting of the following four conditions:
\begin{equation}
\mathrm{EOD} = \mathrm{Orig} \land (\mathrm{Trunc} \lor \mathrm{Bound})
 \land \mathrm{Obs}
\end{equation}

\(\mathrm{Orig}\) (time origin) states that the value originates from
time semantics; it excludes from the definition general integer
overflows unrelated to the Year 2038 problem. \(\mathrm{Trunc}\)
(value truncation) represents truncation of a value due to the width of
a type, and \(\mathrm{Bound}\) (evaluation of a calendar boundary)
represents a calendar-derived boundary embedded in the code; neither is
resolved merely by widening \texttt{time\_t} to 64 bits.
\(\mathrm{Obs}\) (external observability) is a condition that excludes
dead code and harmless values that are later overwritten.
Figure~\ref{fig:eod} shows the relationship among the four conditions.

Of these, \(\mathrm{Orig} \land (\mathrm{Trunc} \lor \mathrm{Bound})\)
can be decided mechanically, albeit approximately, from syntactic
information: the type of a value, its assignment path, and what it is
compared with. \(\mathrm{Obs}\), in contrast, requires a semantic
judgment of whether the value is actually observed from outside.
y2038detect specializes in detecting the former.
It does not analyze how a value flows to an output, so it does not
decide \(\mathrm{Obs}\) in general, and \(\mathrm{Obs}\) is mainly
judged in the manual review described in Section~\ref{sec:eval}.
The exception is the patterns whose detection location is itself an
exit to the outside, namely formatted output and the setting of file
timestamps (Section~\ref{sec:patterns}). For these patterns,
\(\mathrm{Obs}\) largely holds at the detected location; just as
y2038detect approximates \(\mathrm{Orig}\) by the type of a value, it
approximates \(\mathrm{Obs}\) by the kind of exit.

\subsection{Design Principles}

We adopted the following three principles in designing y2038detect.

\begin{itemize}
\item Analysis is based on the AST. Simple text search cannot make
 context-dependent decisions, while requiring a complete build of the
 target project would be too laborious. As a middle ground,
 y2038detect obtains the AST with libclang, provided by LLVM/Clang, and
 analyzes it. On top of the AST analysis, heuristics are applied to
 raise precision. Because suppression by heuristics may cause false
 negatives, two detection modes are provided: the default mode, which
 applies the suppression, and the \texttt{strict} mode, which lifts the
 suppression and also performs additional detection.
\item Ease of use is emphasized, keeping the effort from obtaining the
 tool to starting to use it small. For this reason, the tool is
 implemented in Python and works by simply installing libclang from
 PyPI.
\item The output should be easy to handle for both humans and other
 tools. In addition to text, the tool can produce JSON output so that
 other tools can use y2038detect's results.
\end{itemize}

Based on these principles, we implemented y2038detect as a command-line
tool. y2038detect traverses the AST obtained by parsing C source code
with libclang, and detects, node by node, patterns that may cause the
Year 2038 problem. It runs on Python~3.12 and depends only on the
Python bindings of libclang.

A complete build of the target files is not required. If a
\texttt{compile\_commands.json} generated by CMake, Bear, or similar
tools is given, the include paths and macro definitions of each file
are obtained automatically. Even without it, include paths are resolved
in the order of the \texttt{-I} options given by the user, the header
files used by the compiler installed on the system, and the header
file stubs bundled with the tool, so that analysis is attempted as far
as possible even in an environment where the code cannot be compiled.
Locations that cannot be resolved are recorded as parse errors and
the analysis continues, but type information is unavailable at those
locations, and detections may be missed there. We discuss the extent
of this in Section~\ref{sec:threats}.

y2038detect approximates \(\mathrm{Orig}\) by type, tracking only types
derived from \texttt{time\_t}, including through \texttt{typedef}
chains. Among its detection patterns, narrowing (conversion to a type
with a smaller bit width) corresponds to \(\mathrm{Trunc}\), and
upper-bound checks on \texttt{tm\_year} and the like correspond to
\(\mathrm{Bound}\). Because a value may be unrelated to calendar
time, such as a random seed or CPU time, this is an
over-approximation that regards \(\mathrm{Orig}\) as holding more
widely than it actually does. We analyze its effect in
Section~\ref{sec:semantics}.

\subsection{Example Output}
\label{sec:output}

As an example, we show the output for the following short code
fragment. The code assigns the \texttt{time\_t} variable \texttt{now}
directly to the \texttt{int} struct member \texttt{created\_at}.

\begin{framed}
\begin{verbatim}
#include <time.h>
struct record {
    int created_at;
};
void mark_created(struct record *r)
{
    time_t now = time(NULL);
    r->created_at = now;
}
\end{verbatim}
\end{framed}

The default output has the same format as GCC's diagnostic messages:
the location and the message are followed by the source line and a
\texttt{\^{}} that marks the position.

{\small
\begin{verbatim}
record.c:8:21: warning: implicit conversion of time_t to 'int' may truncate after 2038
      r->created_at = now;
                      ^
\end{verbatim}
}
This example is narrowing on assignment to a struct member (pattern~4
in Table~\ref{table:targets}). Because narrowing appears in the AST as
a type conversion, the message does not depend on the pattern and only
states whether the conversion is implicit or explicit.

With the \texttt{-{}-json} option, the tool outputs in JSON format the
file name, line, column, and message, together with the detected line
and the source lines around it.
{\small
\begin{verbatim}
[
  {
    "file": "record.c",
    "line": 8,
    "col": 21,
    "message": "implicit conversion of time_t to 'int' may truncate after 2038",
    "context": [
      /* 6 preceding lines omitted */
      {"line": 8, "text": "    r->created_at = now;"},
      /* 1 following line omitted */
    ]
  }
]
\end{verbatim}
}

\subsection{Detection Patterns}
\label{sec:patterns}

Table~\ref{table:targets} lists the detection patterns of y2038detect.
Each is applied after following \texttt{typedef} chains to determine
whether the type is derived from \texttt{time\_t}. Narrowing detection
(patterns~1--6) handles six contexts separately, so that narrowing is
detected regardless of whether the value is converted to a narrower
type through assignment, cast, argument passing, storing into a struct
member, a function return value, or a compound assignment operator
(\texttt{+=} etc.). Among the calendar-boundary checks (patterns~7
and~8), upper-bound comparisons of \texttt{tm\_year} are detected not
only against literals but also against constants defined by
\texttt{\#define} macros.

The correspondence with the EOD model is as follows. Patterns~1--6
instantiate \(\mathrm{Trunc}\), and patterns~7 and~8 instantiate
\(\mathrm{Bound}\). Patterns~9--12 capture locations where truncation
due to the width of a type appears through paths other than narrowing.
Pattern~9 captures
locations where a value is interpreted as truncated because the width
indicated by a format specifier differs from the width of
\texttt{time\_t}.
Since the location is a call to a \texttt{printf}-family function,
the value is also output there, so \(\mathrm{Obs}\) largely holds as
well; a string written by \texttt{sprintf} and never used is an
exception.
Patterns~10--12 report, from the mere presence of a
call or an access, timestamp-setting APIs whose \texttt{time\_t} is
limited to 32 bits in 32-bit environments (patterns~10 and~12) and
time fields of file systems that may store only 32-bit timestamps
(pattern~11). Since truncation cannot be confirmed from the types
themselves for these patterns, whether \(\mathrm{Trunc}\) holds is also
left to the manual review.
Conversely, patterns~10 and~12 detect calls that write a timestamp to
a file, so \(\mathrm{Obs}\) largely holds at the detected location.
Pattern~11 reads timestamps and gives no such indication.
Patterns~11 and~12 are enabled only in the
\texttt{strict} mode described below.

\begin{table}[tb]
\caption{Detection patterns of y2038detect}
\label{table:targets}
\centering
\begin{tabular}{r>{\raggedright\arraybackslash}p{0.75\linewidth}}
\toprule
1 & Implicit narrowing of \texttt{time\_t} \\
2 & Explicit cast of \texttt{time\_t} \\
3 & Narrowing when passing a value as a function argument \\
4 & Narrowing when assigning to a struct member \\
5 & Narrowing in a function return value \\
6 & Narrowing in a compound assignment operator (\texttt{+=} etc.) \\
7 & Upper-bound comparison of \texttt{tm\_year} with a value before 2038
 (including \texttt{\#define} constants) \\
8 & Comparison of \texttt{time\_t} with \texttt{0x7FFFFFFF} \\
9 & Format specifier mismatch for a \texttt{time\_t} argument to a
 \texttt{printf}-family function \\
10 & Call to a deprecated timestamp-setting API (\texttt{utime}/\texttt{utimes}/%
 \texttt{lutimes}/\texttt{futimes}) \\
11$^\dagger$ & Access to a timestamp field of \texttt{struct stat}
 (\texttt{st\_mtime} etc.) \\
12$^\dagger$ & Call to \texttt{utimensat}/\texttt{futimens} \\
\bottomrule
\multicolumn{2}{l}{\small $\dagger$ Enabled only in the \texttt{strict} mode}
\end{tabular}
\end{table}

\subsection{False-Positive Suppression Heuristics and the \texttt{strict} Mode}
\label{sec:suppression}

That a type is derived from \texttt{time\_t} does not necessarily mean
that its value actually has meaning as a calendar time. Values of
\texttt{time\_t} are sometimes used for purposes unrelated to the
calendar, such as random seeds, periods given by configuration, and
CPU time, and
detection based on type information alone cannot distinguish these,
which tends to produce false positives. In the default mode,
y2038detect suppresses false positives with the following four
heuristics.

\textbf{(1) Bounded variable check}: Even when a \texttt{time\_t} value
is assigned to a narrower type, the warning is suppressed if the range
of the value is determined arithmetically, since the assignment is then
safe. Specifically, if \texttt{N} is one of the constants 7, 60, 3600,
86400, and 604800, which correspond to units of time, the result of
\texttt{X \% N} is regarded as lying in \([0, N)\) regardless of the
dividend. The same applies when \texttt{N} is a constant expression or
a constant variable whose value is one of these. The result of a
division whose dividend has a determined range is treated likewise.

\textbf{(2) Narrowing suppression for time sink functions}: When a
value derived from \texttt{time\_t} is consumed as an argument with no
calendar meaning, such as a random seed in \texttt{srand(time(NULL))},
the narrowing is regarded as safe and suppressed. The target functions
are the four functions \texttt{srand}, \texttt{srandom},
\texttt{initstate}, and \texttt{srand48}, and only narrowing that
appears directly in the argument of the call is covered.

\textbf{(3) Lower-bound heuristic for \texttt{tm\_year}}: Since
\texttt{tm\_year} counts years from 1900, a compared value less than
100 refers to 1999 or earlier. Such a comparison is likely to be an
intentional past date or an uninitialized value, so it is regarded as
unrelated to the Year 2038 problem, and the detection of pattern~7
(upper-bound comparison) in Table~\ref{table:targets} is suppressed.

\textbf{(4) Suppression comments}: Writing \texttt{// y2038: ignore}
(per line) or \texttt{// y2038: ignore-begin}/\texttt{ignore-end}
(for a range) in the source code explicitly suppresses detections at
those locations.

The \texttt{strict} mode, enabled by the \texttt{-{}-strict} option,
combines two changes of different nature: (A)~lifting the suppression by
some of the above heuristics, and (B)~additionally detecting items that
are not detected in the default mode. (A) disables (1)--(3) and reports
detections that the default mode suppresses. The suppression comments
of (4) remain effective in the \texttt{strict} mode, since they are
explicit instructions from the users themselves. In (B), first, the
\texttt{long}/\texttt{unsigned long} types are treated as narrow types
regardless of their width in the analysis environment, which widens the
scope of patterns~1--6 in Table~\ref{table:targets}. In the default
mode, an assignment to \texttt{long} is not regarded as narrowing when
\texttt{long} is 64 bits in the analysis environment (LP64), and is
detected only when it is 32 bits (LLP64 etc.). In addition, accesses to
the timestamp fields of \texttt{struct stat} and calls to
\texttt{utimensat}/\texttt{futimens} (patterns~11 and~12) are added to
the detection targets. Both (A) and (B) widen the detection scope, but
they also increase false positives.

\section{Application to Open-Source Projects}
\label{sec:eval}

\subsection{Selection of Target Projects}
\label{sec:targets}

As of June 2026, we retrieved projects with \texttt{language:C} in
descending order of stars using the GitHub REST API, and took as
candidates the top 50 projects that were none of the following: forks,
archived, larger than 500,000\,KB, or with a C ratio below
30\%\footnote{See
\url{https://github.com/mar-tusita/y2038detect/blob/v0.9.4/evaluation/results/v0.9.4_20260930/repos.json}
for the list of candidates.}. Of these, \texttt{lizongying/my-tv} had
been misclassified as C by GitHub's linguist because of its bundled
headers, and its actual C ratio was below 30\%; we excluded it and used
the remaining 49 projects as targets. In addition, to examine trends by
domain in Section~\ref{sec:semantics}, we manually assigned each project
to one of eight domains according to its purpose: system-tool,
multimedia, network-tool, library, embedded-firmware, database,
educational, and security.

\subsection{Procedure}

Each project was obtained by a shallow clone of depth~1, and
y2038detect was run in both the default mode and the \texttt{strict}
mode without \texttt{compile\_commands.json}. We recorded detections in
the default mode separately from the additional detections that appear
only in the \texttt{strict} mode. The evaluation was run on Windows.
Since Windows uses LLP64 and \texttt{long} is 32 bits, narrowing to
\texttt{long}/\texttt{unsigned long} is a detection target even in the
default mode.

The 49 target projects contained 26,979 C source files and about
13.88 million lines in total. Using the \texttt{-{}-with-strict} option,
which obtains the results of both the default and \texttt{strict}
modes from a single AST analysis, the whole process of detection, JSON
output, data aggregation, and generation of a document for each
detected location took about 1 hour and 14 minutes.

For every detected location, we inspected the source code by hand and
assigned one of three verdicts based on two successive questions. First,
if the code fragment has no actual Year 2038 risk, the detection is
\texttt{false-positive} (hereafter \texttt{FP}). If there is a risk, it
is \texttt{true-positive} (hereafter \texttt{TP}) if it can be addressed
in the code, for example by widening a type, and \texttt{wontfix} if
the cause lies in a fixed specification outside the code, such as the
on-disk format of a file system, and cannot be addressed in the code.
Hereafter, we call detections judged \texttt{TP} \emph{true defects}.
Although a \texttt{wontfix} cannot be addressed in the code, it is
still a correct detection in that it points to a risky location. We
therefore count both \texttt{TP} and \texttt{wontfix} as correct
detections, and compute precision as \((\text{TP}+\text{wontfix})/
(\text{TP}+\text{wontfix}+\text{FP})\).

Two of the authors made the judgments independently, and disagreements
were resolved by discussion. In doing so, we judged whether
\(\mathrm{Obs}\), which y2038detect does not decide in general, is
satisfied, whether \(\mathrm{Orig}\) and either \(\mathrm{Trunc}\) or
\(\mathrm{Bound}\) substantively hold so that the detection is actually a defect, and
whether it can be addressed in the code.
A detection is thus judged \texttt{TP} or \texttt{wontfix} only when
the reviewers found that the EOD formula holds for it, including
\(\mathrm{Obs}\); that is, when the location is an actual EOD. The
precision reported below is therefore the proportion of candidates
that turn out to be actual EODs, among those y2038detect reports by
approximating \(\mathrm{Orig} \land (\mathrm{Trunc} \lor
\mathrm{Bound})\). It evaluates the tool as a first-pass screening for
EODs, not how accurately the tool decides
\(\mathrm{Orig} \land (\mathrm{Trunc} \lor \mathrm{Bound})\) itself.

\subsection{Results}

Detections were reported in 27 of the 49 projects (about 55\%): 266 in
the default mode and 134 that appear only in the \texttt{strict} mode,
400 in total\footnote{See
\url{https://github.com/mar-tusita/y2038detect/tree/v0.9.4/evaluation/results/v0.9.4_20260930/}
for the detection results of y2038detect, the results of the manual
review, and the data used in the discussion in
Section~\ref{sec:discussion}.}. Table~\ref{table:verdict} shows the
breakdown of the manual review of all 400 detections. If the
detections of both modes were combined, the trend of the default mode would be buried
under the many \texttt{FP}s of the \texttt{strict} mode, so we report
the detections of the default mode separately from those that appear
only in the \texttt{strict} mode (hereafter, \emph{strict-only}). The
precision was about 35\% in the default mode and about 14\% for the
strict-only detections.

\begin{table}[tb]
\caption{Breakdown of verdicts%
. Precision is \((\text{TP}+\text{wontfix})/\text{Detections}\)%
}
\label{table:verdict}
\centering
\begin{tabular}{lrrrrr}
\toprule
 & Detections & TP & wontfix & FP & Precision\\
\midrule
Default mode & 266 & 67 & 25 & 174 & 35\%\\
Strict-only & 134 & 7 & 12 & 115 & 14\%\\
\bottomrule
\end{tabular}
\end{table}

\subsection{Examples}
\label{sec:examples}

As examples of the verdicts, we show detections judged \texttt{TP},
\texttt{FP}, and \texttt{wontfix}.

\texttt{TP} example (\texttt{robertdavidgraham/masscan}): when writing
scan results in JSON format, the timestamp is explicitly cast to
\texttt{int} and printed with \texttt{\%d}.
\begin{framed}
\begin{verbatim}
fprintf(fp, "\"timestamp\": \"%d\", ",
   (int) timestamp,
\end{verbatim}
\end{framed}
Changing the format specifier \texttt{d} to \texttt{PRId64} and
printing the value as \texttt{int64\_t} would represent the correct
value after 2038.

\texttt{FP} example (\texttt{TheAlgorithms/C}):
\begin{framed}
\begin{verbatim}
srand(time(NULL));
random_num = rand() % line_number;
\end{verbatim}
\end{framed}
The return value of \texttt{time(NULL)} is only consumed as the
argument of \texttt{srand()} and has no calendar meaning. This location
was detected only in the \texttt{strict} mode.

\texttt{wontfix} example (\texttt{pbatard/rufus}): the timestamp of a
file (\texttt{persistence.conf}) is stored in the timestamp fields of an
ext2/ext3 inode.
\begin{framed}
\footnotesize
\begin{verbatim}
// Don't care about the Y2K38 problem of ext2/ext3 for a 'persistence.conf' timestamp
if (ctime > UINT32_MAX)
    ctime = UINT32_MAX;
...
inode.i_atime = (uint32_t)ctime;
\end{verbatim}
\end{framed}
The timestamp fields of an inode are fixed at 32 bits by the on-disk
format of ext2/ext3, so the type cannot be widened in the code. As the
comment shows, the developers are aware of the problem.

\section{Discussion}
\label{sec:discussion}

In this section, we first review the overall picture of the detections
obtained by type tracking (Section~\ref{sec:overview}). Next, we
analyze the correctness of the detections by temporal class, to clarify
the limitation of type tracking and the effect of temporal
classification (Section~\ref{sec:semantics}). We then describe the
challenges toward automating temporal classification
(Section~\ref{sec:fpcause}),
trends by domain (Section~\ref{sec:domain}),
and threats to validity (Section~\ref{sec:threats}).

\subsection{Overall Picture of Detection by Type Tracking}
\label{sec:overview}

Type tracking proved effective in identifying true defects. The 74
\texttt{TP}s from both modes span 17 projects in six of the eight
domains, including infrastructure software such as
\texttt{openssl/openssl}. Of the \texttt{TP}s, 34 (about 46\%) were
narrowing to \texttt{long}/\texttt{unsigned long}. These are not a
problem in LP64 environments, but we judged them \texttt{TP} because the
value is truncated in LLP64 environments, where \texttt{long} is 32
bits, and in 32-bit environments where only \texttt{time\_t} has been
widened to 64 bits. This large share suggests that much code assumes
\texttt{long} to be 64 bits. However, the code does not tell whether
this is a deliberate choice that targets only LP64 environments or
whether the fact that the width of \texttt{long} differs between data
models was not taken into account.

On the other hand, type tracking alone resulted in many detections
being \texttt{FP}. As shown in Table~\ref{table:verdict}, of the 266
detections in the default mode, 92 were correct (\texttt{TP} and
\texttt{wontfix}), giving a precision of about 35\%; restricted to
actionable \texttt{TP}s, only 67, about a quarter, remain; and the
precision of the strict-only detections is about 14\%. y2038detect is a
first-pass screening tool that does not judge the correctness of its
detections automatically, and this precision represents the proportion
of the candidates to be checked by hand that were actually defects. In
the next subsection, we analyze why about two thirds of the candidates
are \texttt{FP} even though they all have types derived from
\texttt{time\_t}.

\subsection{Analysis by Temporal Class}
\label{sec:semantics}

To examine how the meaning of a value, which type tracking cannot
distinguish, relates to the correctness of the detections, one of the
authors assigned the \texttt{time\_t} value of each of the 400
detections to a temporal class. The three temporal classes are: a calendar time
itself (\CatCal: the return value of \texttt{time()}, the modification
time of a file, the elements broken down by \texttt{localtime()},
etc.), an elapsed time obtained by subtracting two times
(\CatDiff), and a value that is neither and is unrelated to the
calendar (\CatOther: random and hash seeds, periods given by
configuration, CPU time, monotonic counters, etc.).

\begin{table}[tb]
\caption{Breakdown of verdicts and precision by temporal class%
. Precision is \((\text{TP}+\text{wontfix})/\text{Detections}\)%
}
\label{table:axis1}
\centering
\begin{tabular}{llrrrrr}
\toprule
Mode & Class & Detections & TP & wontfix & FP & Precision\\
\midrule
Default & \RowCal & 143 & 66 & 23 & 54 & 62\%\\
Default & \RowDiff & 50 & 0 & 2 & 48 & 4\%\\
Default & \RowOther & 73 & 1 & 0 & 72 & 1\%\\
Strict-only & \RowCal & 76 & 7 & 12 & 57 & 25\%\\
Strict-only & \RowOther & 58 & 0 & 0 & 58 & 0\%\\
\bottomrule
\end{tabular}
\end{table}

Table~\ref{table:axis1} shows the results. Of the 74 true defects, 73
were classified as \CatCal, and when restricted to values that are
calendar times, the precision in the default mode reaches about 62\%
(89 of 143).

In contrast, the 131 detections classified as \CatOther{} (73 in the
default mode and 58 strict-only) were all \texttt{FP} except for one in
the default mode. They comprise random and hash seeds (66), periods and
timeouts given by configuration or command-line arguments (37), values
used only as bit strings, such as array indices (10), CPU time returned
by \texttt{getrusage()} (8), monotonic counters such as
\texttt{CLOCK\_MONOTONIC} (6), and others. The time sink suppression in
Section~\ref{sec:suppression} is based on the idea that ``a value is
safe if it has no calendar meaning,'' and this idea also applies to
almost all the detections that slipped through the existing
suppression, which leaves room to extend the scope of the suppression
(Section~\ref{sec:fpcause}). The single exception is in the test code
of \texttt{openssl/openssl}: a random seed cast to \texttt{int} becomes
negative after 2038, but the callee does not expect a negative value.
Even a value unrelated to the calendar can be a defect when its sign
matters.

\CATDIFF{} appeared only in the default mode, with 50 detections; none
were true defects, 48 were \texttt{FP}, and 2 were \texttt{wontfix}. An elapsed time is not an absolute value counted from
the epoch but the difference between two times, and it does not grow
large at 2038, so no truncation occurs as long as it is used within the
range that fits in 32 bits. The two \texttt{wontfix}s
(\texttt{latency.c} of \texttt{redis/redis} and
\texttt{valkey-io/valkey}) cannot be fixed by widening the type of the
variable that receives the difference, because one of the operands, a
recorded time, is intentionally stored in 32 bits; the defect lies not
in the difference but in how the time is stored.

On the other hand, 111 detections (54 in the default mode and 57
strict-only) were \texttt{FP} even though they were classified as
\CatCal. Most of them are (i)~related to file times, where obtaining or
comparing the value or calling a timestamp-setting API does not itself
involve truncation (64, of which 49 are strict-only patterns~11
and~12); (ii)~values already broken down into calendar elements whose
range is limited, but which the bounded variable check could not
capture (23); and (iii)~designs that truncate intentionally, such as
the LRU clock and the index format of \texttt{git} (19). Case~(i) is due
to the nature of patterns~10--12, which report candidates merely from
the presence of a call or an access.

From the above, the largest cause of \texttt{FP}s in y2038detect's
detections is that ``having a type derived from \texttt{time\_t}'' and
``the value actually representing a calendar time'' do not necessarily
coincide. From the viewpoint of the EOD model, the detections classified
as \CatOther{} are those for which the approximation of
\(\mathrm{Orig}\) by type (Section~\ref{sec:design}) did not hold.
Conversely, if the temporal class of each value were known, removing
\CatDiff{} and \CatOther{} from the candidates obtained by type
tracking would raise the precision in the default mode from about
35\% to about 62\%. However, this figure is an upper bound that assumes
manual classification; automatic classification would lower it
according to its accuracy. Moreover, as in the
\texttt{openssl/openssl} example above, even a value unrelated to the
calendar can be a defect, so excluding such values uniformly would
cause false negatives.

Since precision counts only actual EODs, including \(\mathrm{Obs}\)
(Section~\ref{sec:eval}), one may ask whether the \texttt{FP}s are
mainly locations where only \(\mathrm{Obs}\), which y2038detect does not
decide in general, fails. When each of the 289 \texttt{FP}s is assigned
to the EOD condition that did not hold, 130 (45\%) are \CatOther{}
values, for which \(\mathrm{Orig}\) does not hold; 137 (47\%) are
\CatDiff{} or \CatCal{} values that are not truncated at the detected
location or that fit in the destination, for which neither
\(\mathrm{Trunc}\) nor \(\mathrm{Bound}\) substantively holds; and 22
(8\%) are \CatCal{} values truncated by design, namely the 19 in
case~(iii) and three other locations that use a truncated time on
purpose. This last group can be read either as \(\mathrm{Trunc}\) not
substantively holding or as \(\mathrm{Obs}\) not holding. Even if all
of them were attributed to \(\mathrm{Obs}\), more than 90\% of the
\texttt{FP}s fail a condition other than \(\mathrm{Obs}\). This
assignment was read off the temporal classes and the reviewers'
comments after the review, not recorded during it.

\subsection{Challenges toward Automating Temporal Classification}
\label{sec:fpcause}

Table~\ref{table:axis1} naturally raises the question of why the tool
does not simply restrict its detections to calendar times from the
start. The answer is that determining the temporal class of a value is
itself the central challenge. The classification in
Section~\ref{sec:semantics} was made by hand, and, as described below,
much of it is beyond what the existing heuristics can decide.

Of the 289 \texttt{FP}s, 130 were \CatOther{} and 48 were \CatDiff;
together, about three fifths (178) are values that are not calendar
times themselves. The existing suppression
heuristics of y2038detect can be seen as a mechanism that partially
performs temporal classification, but they cover only random seeds
(time sink suppression) and cases where the range of a value is
determined arithmetically (bounded variable check); periods, CPU time,
monotonic counters, and the like are not covered. These cannot be
distinguished from the form of the source expression and can be judged
only by reading variable names, comments, and the surrounding context,
so a means different from the existing heuristics based on the form of
expressions is needed.

There were also detections that belong to categories covered by the
existing heuristics but could not be suppressed because of
implementation limitations. For example, in
\texttt{robertdavidgraham/masscan}, narrowing occurs at a variable
declaration and the value is then passed by pointer to the project's
own function, so the time sink suppression did not take effect. In
\texttt{localtime.c} of \texttt{redis/redis} and
\texttt{valkey-io/valkey}, the range of the value is limited by
cumulative subtraction through array elements and function return
values across loops, which the current bounded variable check, which is
confined to a single expression, could not capture.

\subsection{Trends by Domain}
\label{sec:domain}

Table~\ref{table:domain} shows the default-mode detections aggregated
by domain. Density is the number of detections per 10,000 lines. The
database domain, which has the highest detection density (0.801), has
a low precision of about 18\%, whereas network-tool (about 76\%) and
security (about 68\%) tend to be high. The low precision of the
database domain is due to the many values classified as \CatOther{} in
Section~\ref{sec:semantics}, such as durations and logical clocks in
\texttt{redis/redis} and \texttt{valkey-io/valkey}. The high precision
of the network-tool and security domains is presumably due to the many
operations that handle calendar times
at a fixed width, such as writing times into fixed-width formats in
\texttt{robertdavidgraham/masscan} and narrowing to \texttt{long} in
\texttt{openssl/openssl}. The precision of embedded-firmware (about
47\%) is dominated by \texttt{wontfix}s caused by the JFFS2 format
(\texttt{coolsnowwolf/lede} and \texttt{openwrt/openwrt}), and the low
precision of the library domain (about 9\%) by detections in the
internal implementation and test code of \texttt{jart/cosmopolitan}.

\begin{table}[tb]
\caption{Detections by domain (default mode, in descending order of precision)}
\label{table:domain}
\centering
\begin{tabular}{lrrrrr}
\toprule
Domain & Projects & With detections & Detections & Density & Precision\\
\midrule
network-tool & 6 & 5 & 38 & 0.649 & 76\%\\
security & 4 & 2 & 19 & 0.081 & 68\%\\
embedded-firmware & 5 & 4 & 30 & 0.081 & 47\%\\
system-tool & 14 & 8 & 66 & 0.344 & 32\%\\
database & 4 & 2 & 61 & 0.801 & 18\%\\
library & 6 & 4 & 47 & 0.220 & 9\%\\
educational & 4 & 1 & 3 & 0.464 & 0\%\\
multimedia & 6 & 1 & 2 & 0.008 & 0\%\\
\bottomrule
\end{tabular}
\end{table}

\subsection{Threats to Validity}
\label{sec:threats}

The targets are 49 projects selected from the top of the most starred C
projects on GitHub, and they do not necessarily represent C software as
a whole.
The domains were assigned manually by the authors and are coarse; each
domain contains only 4 to 14 projects, and only 1 to 8 of them had
detections. In particular, the 61 detections in the database domain
come from just two projects, \texttt{redis/redis} and
\texttt{valkey-io/valkey}, which are related by a fork, so the trends in
Section~\ref{sec:domain} may reflect the nature of individual projects
rather than of the domain as a whole.

Both the verdicts and the temporal classification were made by the
authors themselves. Since the authors are also the developers of the
tool, the judgments may be biased. Moreover, the temporal
classification was made by a single person.
Since the claims of this paper rely on this classification, confirming
whether reclassification by a third party yields the same trend is
future work. The evaluation was run only on Windows; in LP64
environments, where \texttt{long} is 64 bits, the default-mode
detections, especially narrowing to \texttt{long}, would differ from
the present results.

This evaluation covers only precision and does not measure recall.
Measuring recall requires a ground-truth dataset in which all defects
caused by the Year 2038 problem are identified, but to the best of our
knowledge none is available. The results of this paper therefore show
the correctness of the detected locations, and do not show whether or
how many defects were missed. One source of missed defects is that
there is no guarantee that the 12 patterns in Table~\ref{table:targets}
cover all the ways EOD manifests. In addition, files in which at least
one header specified by \texttt{\#include} could not be resolved account
for about 90\% of all target files (24,191 of 26,979); accurate type
information is not available in those parts, and detections may be
missed there. However, the per-project median of this share is almost
the same for projects with detections (92\%) and without detections
(93\%), so the presence or absence of detections cannot be explained by
header resolution failures alone.
Nevertheless, even with recall unknown, the review confirmed 74 true
defects in 17 projects; type tracking does find actual defects in
real-world code.

The 49 targets contain duplicated code, such as pairs of repositories
related by a fork (\texttt{coolsnowwolf/lede} and
\texttt{openwrt/openwrt}, \texttt{redis/redis} and
\texttt{valkey-io/valkey}) and the same vendored library
(\texttt{civetweb} in \texttt{ventoy/Ventoy}), and the counts in
Table~\ref{table:verdict} do not exclude them. If code whose file
contents are identical or at least 50\% similar is regarded as having
the same origin and detections at the same location are counted once,
33 groups (66 detections in total) of the 400 detections are
duplicates, and the number of detections decreases to 367 (243 in the
default mode and 124 strict-only). Precision decreases slightly, from
about 35\% to about 33\% in the default mode and from about 14\% to
about 12\% for the strict-only detections, but the trends in
Section~\ref{sec:semantics} did not change.

\section{Related Work}
\label{sec:related}

Responses to time rollover problems, including the Year 2038 problem,
are also under way at the level of industry and standards bodies.
Examples include FIRST's Time Security SIG~\cite{first2026}, the
Technical Paper of ITU-T SG17 (XSTP.epoch)~\cite{itu2026}, and the IEEE
recommended practice P4150~\cite{ieee2026}; the source-code defects
caused by the overflow of \texttt{time\_t} that this paper targets form
part of the problems they address.

Various approaches to the Year 2038 problem have been attempted. We
reported a case in which \texttt{time\_t} was kept at 32 bits and the
origin of Unix time was shifted 28 years later, postponing the
manifestation of the problem until 2066~\cite{ohe2019}. We also proposed
a method that identifies the locations to be modified when
\texttt{time\_t} is widened to 64 bits, by narrowing down the candidates
from the difference in compiler warnings before and after the change
while excluding intentional casts~\cite{ohe2023}. Furthermore, a method
for detecting the Year 2038 problem that can remain even after the
widening to 64 bits has been reported and published as the detection
tool y2k38-checker~\cite{hoshina2024}. Part of its detection targets
overlaps with those of y2038detect. y2k38-checker is implemented as a
plugin for the Clang Static Analyzer and requires installing a plugin
built for LLVM~11. In contrast, y2038detect depends only on libclang
distributed via PyPI, and can proceed with analysis without the
target's build environment thanks to header file stubs. We have not
quantitatively compared the detection results of the two tools in this
paper.

As a runtime countermeasure, a method that addresses the problem on
32-bit Linux through time conversion within a time synchronization
protocol has also been proposed~\cite{yabuki2019}. As more general
static analysis techniques, program slicing and data-flow
analysis~\cite{weiser1984} can track the propagation of values
precisely, but their analysis cost is high for large software, and
semantic judgments such as whether a value has calendar meaning must
still be made by humans.

In contrast to the above, y2038detect is characterized by AST analysis
with libclang and heuristics for suppressing false positives, and by an
evaluation in which all 400 detections obtained from 49 real C projects
were manually reviewed.

In a separate paper, we reported a detection method that uses an LLM
based on the EOD model in Section~\ref{sec:eod}~\cite{oe2026llm}. An LLM
can flexibly take semantic context into account, but challenges remain
in applying it exhaustively to a large corpus because of the
nondeterminism of its responses and its execution cost. Since
y2038detect is based on deterministic AST analysis, it always gives the
same result for the same input, and its application to the 49 projects
completes in a little over an hour (Section~\ref{sec:eval}). The two
approaches are complementary, and combining first-pass screening with
semantic judgment by an LLM is a possible future direction.

\section{Conclusion}
\label{sec:conclusion}

In this paper, we developed a prototype of y2038detect, a tool for
detecting the Year 2038 problem based on tracking the \texttt{time\_t}
type, and applied it to 49 highly starred C projects on GitHub. As a
result, it reported 400 candidates in 27 projects, and the manual review
confirmed 74 true defects in 17 projects. Type tracking proved
effective in identifying true defects, but the precision in the default
mode remained at about 35\%. Classifying the detected
\texttt{time\_t} values into temporal classes showed that the main cause
of the false positives is that having a type derived from \texttt{time\_t} and the value
representing a calendar time do not coincide. Among the 131 values
unrelated to the calendar, there was only one true defect, whereas
restricting to values that are calendar times themselves raised the
precision to about 62\%. In other words, detecting the Year 2038
problem requires temporal classification of each value in addition to
type tracking; if this can be done, precision can be
expected to improve substantially. In addition, nearly half of the true
defects were narrowing to \texttt{long}, and we observed many cases in
which code that assumes \texttt{long} to be 64 bits becomes a defect in
LLP64 and other environments.
By domain, we observed that the database domain has many false
positives due to values unrelated to the calendar and that the embedded-firmware domain
has many defects that cannot be addressed because of on-disk formats,
but both trends stem from a small number of projects.

Future work includes automating temporal classification, through stronger data-flow analysis and the use of LLMs that
read variable names and the surrounding context, to improve detection
accuracy, as well as comparative evaluation with existing tools and
larger-scale evaluation.

\section*{Acknowledgments}
This work was supported by the Tsukamoto Gakuin Institute
Education and Research Grant for fiscal year 2026.

\end{document}